\documentclass[sigconf,nonacm]{acmart}
\AtBeginDocument{%
  }

\begin{document}

\title{Definability and Diagonal Fixed Points: \\ A Relative Formulation and Its Limits}

\author{Zayn Wang}
\email{zayn.w@nyu.edu}
\orcid{0009-0006-4133-8181}
\affiliation{%
  \institution{New York University}
  \city{New York}
  \state{New York}
  \country{USA}
}

\newtheorem{remark}{Remark}[section]

\newcommand{\ULC}{\mathsf{ULC}}
\newcommand{\TLC}{\mathsf{TLC}}
\newcommand{\STLC}{\mathsf{STLC}}
\newcommand{\BPLC}{\mathsf{BPLC}}
\newcommand{\tc}{\mathrm{tc}}
\newcommand{\B}{\mathbb{B}}
\newcommand{\C}{\mathcal{C}}
\newcommand{\Obj}{\mathrm{Obj}}
\newcommand{\Mor}{\mathrm{Mor}}
\newcommand{\id}{\operatorname{id}}
\newcommand{\PA}{\mathsf{PA}}
\newcommand{\Lang}{L^{\Box}}
\newcommand{\sent}{\mathsf{sent}}

\newcommand{\FPC}{\mathsf{FPC}}
\newcommand{\FPT}{\mathsf{FPT}}
\newcommand{\DFPT}{\mathsf{DFPT}}
\newcommand{\LFPT}{\mathsf{LFPT}}
\newcommand{\SE}{\mathsf{SE}}
\newcommand{\ev}{\mathsf{ev}}
\newcommand{\DC}{\mathsf{DC}}
\newcommand{\PC}{\mathsf{PC}}
\newcommand{\DPC}{\mathsf{DPC}}
\newcommand{\Diag}{\mathsf{Diag}}
\newcommand{\cp}[1]{\langle #1 \rangle}
\newcommand{\1}{\mathbf{1}}

\newcommand{\Hom}{\mathsf{Hom}}
\newcommand{\Def}{\mathsf{Def}}
\newcommand{\Code}[1]{\Box #1}
\newcommand{\q}[1]{\ulcorner #1 \urcorner}
\newcommand{\eval}{\mathsf{eval}}
\newcommand{\diag}{\mathsf{diag}}
\newcommand{\substCode}{\mathsf{substCode}}
\newcommand{\Rep}{\mathsf{Rep}}

\newcommand{\equivL}{\equiv_L}
\newcommand{\betaconv}{=_{\beta}}

\begin{abstract}
When does a language's ability to represent and evaluate programs suffice to construct a definable fixed point? We factor a Lawvere-style diagonal argument into three conditions on an ambient evaluator: surjective evaluability on definable inputs, definability of modified diagonals, and definability of diagonal values at definable points. The three conditions jointly imply fixed-point completeness, and no pair implies the third in general. For a universal partial Boolean evaluator, we characterize exactly which Boolean postcompositions leave its diagonal partial computable. In this model, strict negation has an ambient fixed point at divergence, outside the selected Boolean values. In ordinary $F_\omega$, a computable external transport for Brown and Palsberg's shallow self-interpreter gives a definable result at each closed diagonal instance. The uniform diagonal has no defining term in $F_\omega$.
\end{abstract}



\maketitle

\section{Introduction}
\label{sec:introduction}

In G\"odel's diagonal lemma \cite{goedel1931ueber}, the diagonal primitive recursive function applies the code of a sentence to itself by replacing a variable inside the sentence, while Curry's fixed point combinator \cite{curry1959combinatory} shares the same concept of self-application. Lawvere's Fixed Point Theorem \cite{lawvere1969diagonal} identifies the sharing argument from a closed Cartesian categorical structure.

The note examines the formalized definability of objects and morphisms inside the structure. The formalized definability structure does not require closure under composition. Under the structure, fixed-point completeness (FPC) is extracted as a property. Following Lawvere's argument for FPC, three structural properties, Surjective Evaluability (SE), Diagonal Closure (DC), and Diagonal-Point Closure (DPC), together suffice to prove FPC.

Counterexamples prove independence of the properties; no two imply the third. In the general structure of lambda calculi or a formal language, the identity map is defined, and closure under composition is assumed. The structure has DC, which holds iff the diagonal evaluator map is definable, and implies DPC.

The structural property analysis applies to the construction by Brown-Palsberg \cite{brown2016breaking}. They define a structure internalizing a self-interpreter in Polymorphically-typed Lambda Calculus. The interpreter builds SE with an ambient transport explicitly. But under instantiation from Church numerals to Boolean terms, DPC holds because all Boolean terms are definable, while DC fails because ambient transport and the diagonal map are not definable.

Section~\ref{sec:definability} defines the framework.
Section~\ref{sec:diagonal} proves the diagonal theorems and examines compositionality and ULC.
Section~\ref{sec:repr-diag} proves the independence of properties by the separating examples.
Section~\ref{sec:typed-interpretation} develops the typed case from Brown--Palsberg's typed representation scheme \cite{brown2017typed}.

\section{Definability and Fixed-Point Completeness}
\label{sec:definability}

\subsection{Ambient Maps and Definability}

For the notion of Fixed-Point Completeness (FPC) of a structure $L$, such as a calculus or a language, definability is introduced by defining an ($L$-)definable map.

\begin{definition}[$L$-Definability Structure]\label{def:definability}
Let $\C_L$ be an ambient category with a terminal object $\1$ and the indicated self-product $A \times A$ whose objects and morphisms provide the mathematical setting for structure $L$.

$\Def_L(f: A \to A')$ is a predicate on morphisms $f \in \C_L(A, A')$, then
$$\Def_L(A, A') \triangleq \{f \in \C_L(A, A') \mid \Def_L(f : A \to A')\},$$ and $L$-definability structure is $\{\Def_L(A,A')\}_{A,A'\in\Obj(\C_L)}$.

A morphism $f:A\to A'$ is called \emph{$L$-definable} if $f\in\Def_L(A,A')$.
An \emph{$L$-definable point} of $A$ is a morphism $q\in\Def_L(\1,A)$.
Every morphism in $\C_L$ is an \emph{ambient morphism}, which may be $L$-definable.

Write $f : A \to A'$ for $f \in \C_L(A, A')$ with context clear.
\end{definition}

\begin{remark}\label{rmk:no-comp}
No closure under identities or composition is assumed for the definable family. Ambient identities and composites of definable morphisms need not be definable.
\end{remark}

\begin{definition}[Equivalence compatible with definability]\label{def:equivalence}
For $A,A'\in\Obj(\C_L)$, let
${\equiv_L^{(A,A')}}\subseteq\C_L(A,A')\times\C_L(A,A')$
be an equivalence relation s.t. for ambient morphisms $f,g \in \C_L(A, A')$,
$(f\equiv_L g\land f\in\Def_L(A,A'))\implies g\in\Def_L(A,A').$
We omit the source and target superscripts when clear.
\end{definition}

\subsection{Term-Induced Definability}\label{subsec:ord-def}

For ordinary term calculi, variable terms provide identities,
and substitution provides composition:

\begin{definition}[Compositional Definability]
\emph{Compositionality} of an $L$-definability structure is defined as:
\begin{enumerate}
  \item $\forall{A \in \C_L}:\Def_L(\id_A:A\to A)$;
  \item $\Def_L(f:A\to B) \land \Def_L(g:B\to C) \implies \Def_L(g\circ f:A\to C)$.
\end{enumerate}
\end{definition}

Then composition with a definable point preserves definability:
$f\in\Def_L(A,B)\land q\in\Def_L(\1,A)\implies f\circ q\in\Def_L(\1,B).$

\subsection{Fixed-Point Completeness (FPC)}

\begin{definition}[Fixed-point completeness (FPC)]
  Let $A \in \Obj(\C_L)$ for $L$-definability structure.
  \emph{Fixed-point completeness (FPC) on $A$} for $L$ is defined as
  $$\FPC_L(A) \triangleq \forall{f\in\Def_L(A, A)}\exists{x \in \Def_L(\1, A)} :  f \circ x \equiv_L^{(\1, A)} x.$$
\end{definition}

FPC requires any definable endomap of $A$ have a fixed point definable by a global point of $A$.

\section{The Relative Diagonal Argument}
\label{sec:diagonal}

\subsection{Representation and Diagonal Closure}

\subsubsection{Surjective Evaluability (SE)}

For an ambient evaluator $\ev:A\times A\to B$ and global
points $p,a:\1\to A$, write $\ev(p,a):=\ev\circ\cp{p,a}$.

\begin{definition}[Surjective Evaluability (SE)]\label{def:SE}
The evaluator $\ev$ satisfies $\SE_L^\ev(A,B)$ if
$$
\forall f\in\Def_L(A,B)\;
\exists p\in\Def_L(\1,A)\;
\forall a\in\Def_L(\1,A):
\ev(p,a)\equiv_L^{(\1,B)}f\circ a.
$$
We call $p$ a definable representative of $f$.
\end{definition}

\begin{remark}\label{rmk:ev_with_surj}
  A heterogeneous evaluator $E:P\times A\to B$ has a separate
representation object $P$. A transport $s:A\to P$ induces the
homogeneous evaluator $\ev_s:=E\circ(s\times\id_A)$.
Theorem~\ref{thm:bp-homogeneous-se} gives sufficient conditions
for this transport to preserve representability in the typed
setting.
\end{remark}

\subsubsection{Diagonal Closure (DC)}

\begin{definition}[Diagonal Closure]

Let $A,B\in\Obj(\C_L), \ev \in \C_L(A\times A,B).$
For $f\in\Def_L(B,B),$
define the ambient diagonal transform $d_f \triangleq f\circ\ev\circ\Delta_A \in \C_L(A, B)$
with the diagonal morphism $\Delta_A \in \C_L(A, A \times A)$.

Diagonal Closure of $L$ from $A$ to $B$ via $\ev$ is defined as
$\DC_L^\ev(A,B)\triangleq\forall{f\in\Def_L(B,B)}:d_f\in\Def_L(A,B).$
\end{definition}

Although $d_f$ exists as an ambient composite, no closure under arbitrary composition is assumed, as Remark~\ref{rmk:no-comp} notes, which DC traces this property.

\subsubsection{Diagonal-Point Closure (DPC)}

\begin{definition}[Diagonal-Point Closure]
Let $A,B\in\Obj(\C_L)$. Diagonal-Point Closure (DPC) of $L$ with $\ev \in \C_L(A \times A, B)$ from $A$ to $B$ is defined as
$\DPC_L^\ev(A,B)\triangleq\forall{p\in\Def_L(\1,A)}:\ev \circ \Delta_A \circ p\in\Def_L(\1,B).$
\end{definition}

DPC specifies the pointwise definability required by the diagonal argument: for every definable point $p$, the self-evaluation $\ev(p,p)$ must remain a definable point of $B$ for the ambient $\ev$.

\subsection{The Diagonal Fixed-Point Theorem}

\begin{theorem}[Diagonal Fixed-Point Theorem]\label{thm:DFPT}
  Let $A, B \in \Obj(\C_L)$ with $\ev \in \C_L(A \times A, B)$ s.t. $\SE^\ev_L(A, B)$, $\DC^\ev_L(A, B)$, and $\DPC^\ev_L(A, B)$, then $\FPC_L(B).$
\end{theorem}
\begin{proof}
  Let $f \in \Def_L(B, B)$, define $d_f := f\circ\ev\circ\Delta_A.$ By $\DC^\ev_L(A, B)$, $d_f \in \Def_L(A, B).$ By $\SE^\ev_L(A, B)$, there exists $\hat{d}_f \in \Def_L(\1, A)$ s.t. 
  $\forall{a \in \Def_L(\1, A)}: \ev\circ\cp{\hat{d}_f, a} \equiv_L^{(\1, B)} d_f\circ a.$
  Since $\hat d_f$ is definable, take $a := \hat d_f$.
  Then $b := \ev\circ\Delta_A\circ\hat{d}_f \equiv_L^{(\1, B)} d_f \circ \hat{d}_f = f \circ \ev\circ\Delta_A\circ\hat{d}_f = f \circ b,$ and by $\DPC_L^\ev, b \in \Def_L(\1, B).$
\end{proof}
Interpret DC as giving the definability of $d_f$, SE as representing the definability of $\hat{d}_f$, and DPC as showing $b$ is definable.

\begin{remark}[Definability]
    DFPT does not require the definability structure closed under identities or compositions but three properties: definability of each relevant diagonal transform (DC), representation of definable maps on definable points (SE), and definability of diagonal self-evaluation on definable points (DPC).
    Informally, $$\SE^\ev_L(A, B) + \DC^\ev_L(A, B) + \DPC_L^\ev(A, B) \Rightarrow \FPC_L(B).$$
\end{remark}

\begin{remark}[Definability at a representing index]
For each $f\in\Def_L(B,B)$, it suffices to have a definable
point $p$ representing $d_f$ such that
$\ev(p,p)\in\Def_L(\1,B)$. Indeed, setting $a=p$ in the
representation equation gives
$\ev(p,p)\equiv_L^{(\1,B)}f\circ\ev(p,p)$, so $\ev(p,p)$
is a definable fixed point of $f$.

In the presence of SE and DC, this condition is strictly
weaker than DPC. Take $A=\{p,q\}$ and $B=\{0,1\}$ in
$\mathsf{Set}$ with equality. Select both points of $A$ and
only the point $0$ of $B$. Let the sole definable map $A\to B$
be $\delta$, with $\delta(p)=0$ and $\delta(q)=1$, and let
$\id_B$ be the sole definable endomap of $B$. Set
$\ev(a,x)=\delta(x)$. Both rows represent $\delta$, and the
only modified diagonal is $d_{\id_B}=\delta$, giving SE and
DC. The representative $p$ gives a definable value $0$.
DPC fails at $q$, where the diagonal value is $1$.
\end{remark}

\subsubsection{Tableau Interpretation}

The rows and columns of Table~\ref{tab:DFPT_intp} are indexed by
definable points of $A$. For a definable endomap $f$, DC makes
$d_f:=f\circ\ev\circ\Delta_A$ definable, and SE supplies a row
$p$ with $\ev(p,a)\equiv_L^{(\1,B)}d_f\circ a$ at every
column $a$. At column $p$, the entry $b:=\ev(p,p)$ therefore
satisfies $b\equiv_L^{(\1,B)}f\circ b$. DPC makes $b$ a
definable point of $B$.

\begin{table}[ht!]
    \caption{Our Interpretation of DFPT}
    \label{tab:DFPT_intp}
    \centering\small
    \begin{tabular}{c c c c c c}
    \toprule
    $\ev$ & $a_0$ & $a_1$ & $\cdots$ & $p$ & $\cdots$ \\
    \midrule
    $a_0$ & \fbox{$\ev(a_0,a_0)$} & $\ev(a_0,a_1)$ & $\cdots$ & $\ev(a_0,p)$ & $\cdots$ \\
    $a_1$ & $\ev(a_1,a_0)$ & \fbox{$\ev(a_1,a_1)$} & $\cdots$ & $\ev(a_1,p)$ & $\cdots$ \\
    $\vdots$ & $\vdots$ & $\vdots$ & $\ddots$ & $\vdots$ & \\
    $p$ & \fbox{$d_f(a_0)$} & \fbox{$d_f(a_1)$} & $\cdots$ & \fbox{\shortstack{$\ev(p,p)$\\$d_f(p)$}} & $\cdots$ \\
    $\vdots$ & $\vdots$ & $\vdots$ & & $\vdots$ & $\ddots$  \\
    \bottomrule
    \end{tabular}
\end{table}

\subsubsection{Relation to Lawvere, Yanofsky, and Roberts}

    The well-known version of Lawvere's Fixed-Point Theorem (LFPT) \cite{lawvere1969diagonal} works in a CCC: if there exists a weakly point-surjective morphism $e : A \to B^A$, then every endomorphism $f : B \to B$ has a fixed point. The morphism $e$ induces an evaluator $$\ev_e
:=
\operatorname{eval}
\circ
(e\times\id_A)
:
A\times A\to B.
$$ 

Weak point-surjectivity requires the existence of a global point $p:\1\to A$ for every morphism
$g:A\to B$ s.t.
$\forall a:\1\to A,\ev_e(p,a)=g\circ a.$

Our SE condition relativizes the maps, representatives, and
inputs to their definable families, and replaces equality
by the chosen equivalence.

DC and DPC hold if $\Def_L(X,Y)=\C_L(X,Y)$ for every relevant pair of objects.
DFPT recovers the finite-product form of Lawvere's theorem if the equivalence is the equality.

Yanofsky~\cite[Remark~5]{yanofsky2003universal} observes that the argument only requires representatives for modified diagonals.

Roberts~\cite[Theorem~14]{roberts2023substructural} derives a
fixed $t$-point from a representative of a single modified
diagonal. In our setting, the corresponding representation
equation yields an ambient fixed point up to the chosen
equivalence. DPC supplies the additional conclusion that this
point belongs to the selected definable family. The partial
Boolean example shows where this distinction matters: the
diagonal equation has a solution at $\bot$, and the selected
points consist of the two Boolean values.

\subsection{The Compositional Case}

\begin{theorem}[Diagonal closure under compositionality]
\label{thm:oc-dpc-dc}
Let $L$ be a compositional definability structure and let
$\ev:A\times A\to B$ be an ambient evaluator. Set
$\delta:=\ev\circ\Delta_A$. Then
$$
\DC_L^\ev(A,B)\iff \delta\in\Def_L(A,B).
$$
Either condition implies $\DPC_L^\ev(A,B)$.
\end{theorem}

\begin{proof}
Assume $\DC_L^\ev(A,B)$.
DC gives $d_{\id_B}
=\id_B\circ\ev\circ\Delta_A
=\delta
\in\Def_L(A,B)$ since $\id_B\in\Def_L(B,B)$.

Conversely, assume $\delta\in\Def_L(A,B)$.
For $f\in\Def_L(B,B)$, compositional closure gives
$d_f=f\circ\delta\in\Def_L(A,B).$
So $\DC_L^\ev(A,B)$.

Finally, assume $\delta\in\Def_L(A,B)$. For 
$p\in\Def_L(\1,A)$, compositional closure gives
$\ev\circ\Delta_A\circ p
=\delta\circ p
\in\Def_L(\1,B).$
So $\DPC_L^\ev(A,B)$.
\end{proof}

\begin{corollary}[Compositional Diagonal Fixed-Point Theorem]
\label{cor:compositional-DFPT}
Let $L$ be a compositional definability structure with an ambient evaluator $\ev:A\times A\to B$, then $\SE_L^\ev(A,B)\land\ev\circ\Delta_A\in\Def_L(A,B)\implies\FPC_L(B).$
\end{corollary}

\begin{proof}
By Theorem~\ref{thm:oc-dpc-dc}, definability of the diagonal gives DC and DPC; the conclusion then follows by Theorem~\ref{thm:DFPT}.
\end{proof}

\begin{remark}[Closure under composition with points suffices]
For $\SE_L^\ev(A,B)\land\DC_L^\ev(A,B)\implies\FPC_L(B),$
full compositional definability is unnecessary, but assume
$g\in\Def_L(A,B)\land p\in\Def_L(\1,A)\implies
g\circ p\in\Def_L(\1,B).$

For definable $f:B\to B$,
DC and SE give a definable transform $d_f$
and representative $p$.
So $d_f\circ p$ is definable and
$\ev(p,p)\equiv_L^{(\1,B)}d_f\circ p.$
Compatibility of equivalence with definability 
gives $\ev(p,p)$ definable with remaining fixed-point argument unchanged.
\end{remark}

\subsection{Untyped Lambda Calculus}\label{subsec:ulc}

Let $\Lambda$ be the set of closed untyped lambda terms. For $M\in\Lambda$, let the corresponding global point $p_M:1\to\Lambda$ with
$\Def_{\ULC}(\1,\Lambda)=\{p_M\mid M\in\Lambda\}.$

The equivalence on global points is induced by the $\beta$-equivalence: 
$p_M \equiv_{\ULC}^{(\1,\Lambda)} p_N \iff M\equiv_\beta N.$

For ambient maps $g,h:\Lambda\to\Lambda,$
define
$$g\equiv_{\ULC}^{(\Lambda,\Lambda)}h\triangleq\forall M\in\Lambda:g(M)\equiv_\beta h(M).$$

Every closed term $F\in\Lambda$ induces an ambient map $f_F:\Lambda\to\Lambda$
defined by $f_F(M):=FM.$

Define the ULC-definable endomaps by representation up to the
chosen equivalence:
$g\in\Def_{\ULC}(\Lambda,\Lambda)$
iff there exists $F\in\Lambda$ s.t.
$g\equiv_{\ULC}^{(\Lambda,\Lambda)}f_F.$

\begin{proposition}[FPC characterization for ULC]\label{pps:FPC_ULC_char}
    $$\FPC_{\ULC}(\Lambda)
\iff
\forall_{F\in\Lambda}
\exists_{X\in\Lambda}:
X\equiv_\beta FX.$$
\end{proposition}
\begin{proof}
Let $f\in\Def_\ULC(\Lambda,\Lambda)$. Choose a closed term
$F\in\Lambda$ such that $f(M)\equiv_\beta FM$ for every $M\in\Lambda$.
For each closed $X\in\Lambda$,
$$
f\circ p_X\equiv_\ULC^{(\1,\Lambda)}p_X
\quad\Longleftrightarrow\quad
f(X)\equiv_\beta X
\quad\Longleftrightarrow\quad
FX\equiv_\beta X.
$$
Conversely, every $F\in\Lambda$ induces a definable endomap $f_F$.
Applying the same equivalence to $f_F$ proves the reverse implication.
\end{proof}

\begin{theorem}[FPC of ULC]\label{thm:FPC_ULC}
The untyped lambda calculus is fixed-point complete on terms. 
\end{theorem}

\begin{proof}[Proof by Curry's Fixed Point \cite{barendregt2011lambda}.]
Let $F : \Lambda$ be arbitrary, and choose $x$ not to be the free variable in $F$. Define
$H := \lambda{x}.F(xx),$
then $X:=HH=(\lambda{x}.F(xx))H\to_\beta F(HH).$
Therefore, $$\forall_{F \in \Lambda}\exists_{X\in\Lambda}: X \equiv_\beta FX.$$
Thus, by Prop.~\ref {pps:FPC_ULC_char}, $X := HH$ is a fixed point of $F$; formally, $p_X$ is a fixed point of the induced map $ f_F$. ULC is FPC on terms.
\end{proof}

\begin{proof}[Proof by DFPT]
  Proof by proving SE, DC, DPC. Refer to Appx.~\ref{app:ulc}.
\end{proof}

\section{Representability and Diagonalization}\label{sec:repr-diag}

\subsection{Projection Evaluation: Failure of SE}

Use pure STLC with term-induced definability and pointwise $\beta$-equivalence, as in Section~\ref{subsec:ulc}.
Let $o$ be an atomic type and 
$\B:=o\to o\to o,
\mathsf{t}:=\lambda u:o.\lambda v:o.u,
\mathsf{f}:=\lambda u:o.\lambda v:o.v.$
Define
$\operatorname{not}:=\lambda b:\B.\lambda u:o.\lambda v:o.b\,v\,u.$

Let $\B$ be the Boolean type of STLC and let
$\ev:\B\times\B\to\B$
be the second projection:
$\ev(b',b):=b.$

\begin{theorem}[STLC is not FPC at Boolean type]\label{thm:notFPC_STLC}
    In pure STLC without constants, $\neg\FPC_\STLC(\B)$, i.e. there exists definable closed term (typed closed term) $f$ in STLC with no term $x$ satisfying $x \equiv_\beta fx.$
\end{theorem}

\begin{proof}
In pure STLC with no constants at the atomic type $o$, every
closed $\beta$-normal form of type $o\to o\to o$ is
$\mathsf{t}$ or $\mathsf{f}$. Indeed, after two abstractions,
the normal body has type $o$ in the context $u:o,v:o$, so it
must be $u$ or $v$. Negation interchanges these two distinct
normal forms. By normalization and confluence, no closed
$b:\B$ satisfies $b\equiv_\beta\operatorname{not}(b)$.
\end{proof}

\begin{lemma}[STLC is DC]
    $\DC_\STLC^\ev(\B, \B).$
\end{lemma}
\begin{proof}
Let $f\in\Def_{\STLC}(\B,\B),$
$d_f=f\circ\ev\circ\Delta_\B=f$ since $\ev\circ\Delta_\B=\id_\B.$
So $d_f\in\Def_{\STLC}(\B,\B).$
\end{proof}

\begin{lemma}[STLC satisfies DPC]
$\DPC_{\STLC}^\ev(\B,\B).$
\end{lemma}

\begin{proof}
For definable Boolean point $p\in\Def_{\STLC}(\1,\B),$
$\ev\circ\Delta_\B\circ p =p.$
So diagonal self-evaluation preserves definable points.
\end{proof}

However, for STLC, SE would fail on Boolean $\B$:

\begin{lemma}[STLC is not SE]\label{lem:notSE_STLC}
    $\neg\SE_{\STLC}^\ev(\B,\B).$
\end{lemma}
\begin{proof}
For a definable representative
$p\in\Def_{\STLC}(\1,\B)$
and a definable Boolean point $a$,
$\ev(p,a)=a.$
So every evaluator row has the behavior of the identity map.

At $p_{\mathsf{t}}$, every row returns $p_{\mathsf{t}}$, whereas negation returns $p_{\mathsf{f}}$ up to $\beta$-equivalence. The two points are inequivalent, so no row represents negation.
\end{proof}

Thus, $\DC+\DPC\not\Rightarrow\SE.$

\subsection{The Shift Fragment: Failure of DC}

Take $\mathsf{Set}$ with ordinary equality.
Define the selected families
$\Def_{L_S}(\1,\omega)\triangleq\{p_n\mid n\in\omega\},
\Def_{L_S}(\omega,\omega)\triangleq\{S^k\mid k\in\omega\},$
where $p_n$ selects $n$ and $S(n)\triangleq n+1$.
The selected closed terms are $S^n0$, and the selected unary
terms are $S^kx$. Weakening a closed term into a unary context
would give a constant map outside the selected unary family.

\begin{theorem}[$L_S$ is not FPC]\label{thm:notFPC_L_S}
    $\neg\FPC_{L_S}(\omega)$, i.e. there is a definable map $f : \omega \to \omega$ in $L_S$ which for all naturals $n \in \omega$, $n \neq f(n).$
\end{theorem}
\begin{proof}
    Take $f = S$, then for naturals $n = S^k0 \in \omega$, $f(n) =_\omega S^{k + 1}0 \neq_\omega S^k0.$
\end{proof}

\begin{lemma}[SE of $L_S$]\label{thm:SE_L_S}
    $L_S$ is SE from naturals to naturals with $\ev : \omega \times \omega \to \omega := (x, y) \mapsto S^xy$, i.e. $\SE_{L_S}^\ev(\omega, \omega).$
\end{lemma}
\begin{proof}
    Let $f \in \Def_{L_S}(\omega, \omega),$ then there exists $\hat{f} \in \omega$ s.t. $f = S^{\hat{f}}$. Then $\forall_{a \in \omega}: \ev(\hat{f}, a) = S^{\hat{f}}a \equiv_{L_S} fa.$\end{proof}

\begin{lemma}[$L_S$ satisfies DPC]
\label{lem:DPC_LS} $\DPC_{L_S}^\ev(\omega,\omega).$
\end{lemma}

\begin{proof}
For definable points $p_n$, $\ev(n,n)=2n.$
Since every natural number determines a definable point, $p_{2n}\in\Def_{L_S}(\1,\omega).$
So diagonal self-evaluation preserves definable points.
\end{proof}

\begin{lemma}[$L_S$ is not DC]
    $\neg\DC_{L_S}^\ev(\omega,\omega).$ Definable map(s) on $\omega \to \omega$ in $L_S$ is not diagonalizable by $\omega$ with $\ev$.
\end{lemma}
\begin{proof}
    Let $f=\id_\omega=S^0$ with diagonal transform $d_f(n)=\ev(n,n)=2n$.
    $\ev\circ\Delta_\omega\circ p_n=p_{2n}.$
    Suppose $d_f=S^k$ for fixed $k$, then $d_f(0)=0$ forces
    $k=0$, but $d_f(1)=2$ forces $k=1$, a contradiction.
    Thus, $d_f\notin\Def_{L_S}(\omega,\omega)$.
    DPC is established since each value $2n=S^{2n}(0)$ is a definable point
    which does not make $d_f$ a definable unary map.
\end{proof}

Thus,
$\SE+\DPC\not\Rightarrow\DC.$

This example extends to a compositional definability structure
by adjoining the identity on each object and selecting no
further maps. The iterates of $S$ compose, and composing an
iterate with a selected point gives another selected point.
Thus the separation between DPC and DC persists under
compositionality. The negation example instead fails closure
under composition with points.

\subsection{The Negation Structure: Failure of DPC}

Take $\mathsf{Set}$ with ordinary equality.
Let the terminal object $\1:=\{\bullet\}$,
$A:=\{\ast\}$, s.t. $\bullet\ne\ast$, and $B:=\{T,F,\bot\}$.

Write $p_\ast:\1\to A$ and $p_b:\1\to B$
for the corresponding global points.
Let $\Def_{L_\neg}(\1,A)=\{p_\ast\}, \Def_{L_\neg}(\1,B)=\{p_T,p_F\},$ and
$\Def_{L_\neg}(A,B)=\{c_\bot\}, \Def_{L_\neg}(B,B)=\{\neg'\},$
where $c_\bot(\ast)=\bot$,
$\neg'(T)=F$, $\neg'(F)=T$, and $\neg'(\bot)=\bot$.

\begin{theorem}[$L_\neg$ is not FPC]\label{thm:notFPC_L_neg}
    $\neg\FPC_{L_\neg}(B)$.
\end{theorem}

\begin{proof}
    The only endomap on $B$ for $L_\neg$ is $\neg'$, and by definition the only fixed point in the ambient is $\bot$. However, $p_\bot\notin\Def_{L_\neg}(\1,B)$.
\end{proof}

\begin{remark}
The definability structure $L_\neg$ is intentionally
non-compositional. In particular, $c_\bot\in\Def_{L_\neg}(A,B)$
and $p_\ast\in\Def_{L_\neg}(\1,A),$
but
$c_\bot\circ p_\ast=p_\bot\notin\Def_{L_\neg}(\1,B).$
Thus, $L_\neg$ does not satisfy point-composition closure.
\end{remark}

Let evaluator $\ev : A \times A \to B$ with $\ev(*, *) = \bot$.

\begin{lemma}[SE of $L_\neg$]
\label{lem:SE_L_neg}
$\SE_{L_\neg}^\ev(A,B).$
\end{lemma}

\begin{proof}
The only definable map from $A$ to $B$ is $c_\bot\in\Def_{L_\neg}(A,B).$
Let the unique definable point
$p_\ast\in\Def_{L_\neg}(\1,A)$
as its representative.

Since $p_\ast$ is the only definable point of $A$, it suffices to
check that $\ev(p_\ast,p_\ast)=p_\bot=c_\bot\circ p_\ast.$
So $p_\ast$ represents $c_\bot$ on every definable global point of
$A$, then $\SE_{L_\neg}^\ev(A,B).$
\end{proof}

\begin{lemma}[DC of $L_\neg$]
\label{lem:DC_L_neg}
    $\DC_{L_\neg}^\ev(A,B).$
\end{lemma}

\begin{proof}
The only definable endomap of $B$ is $\neg'\in\Def_{L_\neg}(B,B).$
Its diagonal transform is
$d_{\neg'}:=\neg'\circ\ev\circ\Delta_A.$

Since $A=\{\ast\}$, $d_{\neg'}(\ast)=\neg'(\ev(\ast,\ast))=\neg'(\bot)=\bot.$
Therefore,
$d_{\neg'}=c_\bot.$
And $c_\bot\in\Def_{L_\neg}(A,B),$
the diagonal transform is definable. Hence,
$\DC_{L_\neg}^\ev(A,B).$
\end{proof}

\begin{lemma}[$L_\neg$ is not DPC]
\label{lem:notDPC_L_neg} $\neg\DPC_{L_\neg}^\ev(A,B).$
\end{lemma}

\begin{proof}
The only definable point of $A$ is $p_\ast\in\Def_{L_\neg}(\1,A).$
Its diagonal self-evaluation is $
\ev\circ\Delta_A\circ p_\ast=p_\bot.$
However, by definition,
$p_\bot\notin\Def_{L_\neg}(\1,B).$
Therefore, diagonal self-evaluation does not preserve definable points,
so $\neg\DPC_{L_\neg}^\ev(A,B).$
\end{proof}

Thus, $\SE+\DC\not\Rightarrow\DPC.$

\subsubsection{Partial computation and Boolean values}

Work in $\mathbf{Set}$ with ordinary equality. Let $A=\mathbb{N}$,
$V=\{0,1\}$, and $B=V\cup\{\bot\}$. Take every natural number as a
definable point of $A$ and only the values in $V$ as definable points
of $B$. The definable maps $A\to B$ are the partial computable
Boolean-valued functions, extended by $\bot$ on undefined inputs.
Let $U:A\times A\to B$ be the universal evaluator from an acceptable
numbering of these partial functions~\cite{rogers1987theory}.

\begin{proposition}
For an ambient endomap $h:B\to B$, the modified diagonal
$d_h(n)=h(U(n,n))$ is definable if and only if $h$ is strict
or $h$ is constant.
\end{proposition}

\begin{proof}
If $h(\bot)=\bot$, simulate $U(n,n)$. If the simulation returns
$v\in V$, consult the finite table for $h$ and return $h(v)$
when it lies in $V$. If the table gives $\bot$, diverge.
If $h$ is constant, $d_h$ is the corresponding constant map,
which is definable.

For the converse, suppose $h(\bot)=b\in V$ and $h$ is nonconstant.
Choose $v\in V$ with $h(v)\neq b$. Let
$K=\{n\in\mathbb{N}:U(n,n)\neq\bot\}$, the diagonal halting set.
By the $s$-$m$-$n$ theorem, there is a total computable function
$c$ such that program $c(n)$ ignores its input, simulates $U(n,n)$,
and returns $v$ if that simulation halts. Hence
$$
d_h(c(n))=b \quad\Longleftrightarrow\quad n\notin K.
$$
If $d_h$ were definable, simulating $d_h(c(n))$ and accepting
exactly when it returns $b$ would semidecide the complement of
$K$. Since $K$ is computably enumerable and undecidable, its
complement is not computably enumerable.
\end{proof}

Thus the largest family of endomaps compatible with DC for
this evaluator consists of the strict and constant maps.
These are precisely the Scott-continuous endomaps of the flat
Boolean domain. A monotone endomap sending $\bot$ to a Boolean
value $b$ must send every element to $b$. Strict and constant
maps are monotone, and every monotone endomap of this finite
domain preserves directed suprema.

Take the strict and constant endomaps of $B$ as the definable
endomaps. Universality gives SE, and the proposition gives DC.
For strict negation $\mathsf{not}$, let $e$ represent
$d_{\mathsf{not}}$. At $e$ the representation equation gives
$$
U(e,e)=\mathsf{not}(U(e,e)).
$$
The only solution in $B$ is $\bot$. Thus DPC fails at $e$, and
strict negation witnesses failure of fixed-point completeness
on the selected Boolean values.

\subsection{Independence over General Definability Structures}

\begin{theorem}[Independence of SE, DPC, and DC]
Over general definability structures, none of SE, DPC, and DC
follows from the conjunction of the other two.
\end{theorem}

\begin{proof}
The shift calculus witnesses $\SE+\DPC+\neg\DC.$
STLC at Boolean type with the projection evaluator witnesses $\DC+\DPC+\neg\SE.$
The negation calculus witnesses $\SE+\DC+\neg\DPC.$
\end{proof}

\subsubsection{Fixed-Point-Free Maps as Obstructions}
\label{ssubsec:fpc-obstruction}

\begin{corollary}
If $\neg\FPC_L(B)$, for an ambient evaluator
$\ev:A\times A\to B$,
$$
\neg\bigl(
  \SE_L^\ev(A,B)\land
  \DC_L^\ev(A,B)\land
  \DPC_L^\ev(A,B)
\bigr).
$$
\end{corollary}

\begin{proof}
Contrapositive of Theorem~\ref{thm:DFPT}.
\end{proof}

\subsubsection{Interpretation}
\label{ssubsec:independence-interpretation}

The three independent properties follow from the three stages of constructing the diagonal fixed point.

DC concerns the definability of the modified diagonal map $d_f$.
SE shows the existence of a definable representative for that map.
DPC concerns whether such a representative may be diagonally self-evaluated while remaining a definable point.

Thus, the three properties distinguish definability of diagonal transformation, representability, and admissibility of diagonal self-evaluation. The separation above shows that none of these capabilities is forced by the other two in a definability structure.

The untyped lambda calculus provides a natural setting in which all three conditions hold simultaneously. We now examine how its syntax realizes them.

\section{Typed Interpretation and External Representation Transport}
\label{sec:typed-interpretation}

\subsection{The Brown--Palsberg Representation Scheme}

We work in ordinary $F_\omega$ and use Brown and Palsberg's
shallow representation~\cite[Section~3.3]{brown2016breaking}.
We write $\BPLC$ for this presentation. Let
$I:=\forall\alpha:\star.\,\alpha\to\alpha$ and
$i:=\Lambda\alpha:\star.\,\lambda x:\alpha.\,x$, and the corresponding representation type $R_\rho \triangleq I\to\rho$ for type $\rho$.

\subsubsection{Typed representation and interpretation}

For closed terms
$\vdash_\BPLC M:\rho$, a closed representation $\vdash_\BPLC\overline M:R_\rho$
in $\beta$-normal form. The interpreter $u_\rho := \lambda q:R_\rho.\,q\,i :R_\rho\to\rho,$
satisfies $u_\rho\,\overline M \to_\beta^* M$ \cite[Thm.~3.4~and~3.5]{brown2016breaking}.

$M\mapsto\overline M$ is a representation construction at the metatheoretic level, as an internally definable quotation function is not assumed.

\subsubsection{Representing definable maps}

We use the term-induced definability structure of
Definition~\ref{def:definability}. Here $\equiv_\beta$ is
conversion generated by the term-application and type-application
$\beta$-rules of $F_\omega$, taken up to $\alpha$-equivalence.
Type conversion in typing judgments is the usual type conversion
of $F_\omega$.

For a closed type $T$, let $\mathcal T_T$ be its carrier of raw
closed terms. Take the type-labeled finite products of these
carriers as objects, with set-functions as ambient morphisms.
Write $T$ also for its carrier when the distinction is clear.

For a map from $\prod_i\mathcal T_{T_i}$ to
$\prod_j\mathcal T_{S_j}$, definability means that each output
coordinate is represented by a term $F_j:S_j$ in the context
$x_i:T_i$, with agreement up to $\beta$-equivalence after
substituting every tuple of closed inputs. Equivalence of
ambient maps is pointwise $\beta$-equivalence in every
coordinate. The empty context gives the definable points.
Variables represent identities, and simultaneous substitution
represents composition, using congruence of $\beta$-equivalence.

For ambient maps $f,g:\mathcal T_A\to\mathcal T_B$, define
$$
f\equiv_\BPLC g
\triangleq
\forall M\in\mathcal T_A:
f(M)\equiv_\beta g(M).
$$
Define $\Def_\BPLC(f:A\to B)$ as
$$
\exists F:
(\vdash F:A\to B
\land
\forall M\in\mathcal T_A:
f(M)\equiv_\beta F\,M)
.
$$

We also define $p_M$ as the definable global point corresponding to a
closed term $M$.

Let $P:=R_{A\to B},$ then the interpreter induces a definable evaluator
$E:P\times A\to B,E(p,a):=(u_{A\to B}p)a$ with $R \equiv_\beta R' \implies (u_{A \to B}R)M \equiv_\beta (u_{A \to B}R')M$.

\begin{lemma}[Representation through the typed interpreter]
\label{lem:bp-heterogeneous-representation}
For $f\in\Def_\BPLC(A,B)$, there exists a definable point
$r_f\in\Def_\BPLC(\1,P)$ s.t.
$$
\forall a\in\Def_\BPLC(\1,A):
E\circ\cp{r_f,a}
\equiv_\BPLC^{(\1,B)}
f\circ a.
$$
\end{lemma}

\begin{proof}
Let $f\in\Def_\BPLC(A,B)$. There exists a closed term $F: A\to B$ representing $f$. The term $\overline F$ is a closed term of type $P$. So $r_f:=p_{\overline F}\in\Def_\BPLC(\1,P).$

Let $a:=p_M\in\Def_L(\1,A)$. 
$E(\overline F,M)=(u_{A\to B}\,\overline F)\,M\equiv_\beta FM$ by soundness of the interpreter and congruence of application.
Since $F$ represents $f$,
$E\circ\cp{r_f,a}\equiv_\BPLC^{(\1,B)}f\circ a.$
\end{proof}

The $\BPLC$-definability structure provides properties in Section~\ref{sec:repr-diag}. To obtain homogeneous SE, apply the generalization described in Remark~\ref{rmk:ev_with_surj}.

\subsection{Transporting Representatives}

\begin{theorem}[SE from a transport of definable representatives]
\label{thm:bp-homogeneous-se}
Assume there exists an ambient morphism $s: A\to P$
s.t. every definable point of $P$ has a definable preimage
up to the chosen equivalence:
$$
\forall r\in\Def_\BPLC(\1,P)\;
\exists q\in\Def_\BPLC(\1,A):
s\circ q
\equiv_\BPLC^{(\1,P)}
r.
$$
Let $\ev_s:=E\circ(s\times\operatorname{id}_A):A\times A\to B.$
Then $\SE_\BPLC^{\ev_s}(A,B).$
\end{theorem}

\begin{proof}
Let $f\in\Def_\BPLC(A,B)$.
By Lemma~\ref{lem:bp-heterogeneous-representation}, there exists
$r_f\in\Def_\BPLC(\1,P)$ s.t. 
$$
\forall a\in\Def_\BPLC(\1,A):
E\circ\cp{r_f,a}
\equiv_\BPLC^{(\1,B)}
f\circ a.
$$

There exists
$q_f\in\Def_L(\1,A)$ s.t. $s\circ q_f \equiv_\BPLC^{(\1,P)} r_f$ by assumptions. For $a\in\Def_L(\1,A)$, by compatibility of $E$ with $\beta$-equivalence:
$$
\begin{aligned}
\ev_s\circ\cp{q_f,a}
&=
E\circ(s\times\operatorname{id}_A)\circ\cp{q_f,a}
\\
&=
E\circ\cp{s\circ q_f,a}
\\
&\equiv_\BPLC^{(\1,B)}
E\circ\cp{r_f,a}
\\
&\equiv_\BPLC^{(\1,B)}
f\circ a.
\end{aligned}
$$
$q_f$ represents $f$ via $\ev_s$ on every definable point
of $A$. So
$\SE_\BPLC^{\ev_s}(A,B).$
\end{proof}

\begin{remark}[Scope of the transport hypothesis]
Theorem~\ref{thm:bp-homogeneous-se} does not establish the existence of $s$
but a homogeneous SE when the transport of representatives is available.

The hypothesis is stronger than necessary: it suffices that the
image of $s$ contains, up to represented behavior, enough
representatives to cover every map in $\Def_\BPLC(A,B)$.

Furthermore, the ambient morphism $s$ is not required to be $\BPLC$-definable by Def.~\ref{def:SE} of SE.
\end{remark}

\subsection{A Concrete Transport Using Church Numerals}

\newcommand{\Nat}{\mathrm{Nat}}

Let
$\Nat := \forall X:\star.\,(X\to X)\to X\to X, \B := \forall X:\star.\,X\to X\to X, P := R_{\Nat\to\B}.$
Write $\mathsf{t}:=\Lambda X:\star.\lambda x:X.\lambda y:X.\,x$
and use the closed term
$$
\mathsf{not}:=
\lambda b:\B.\,\Lambda X:\star.\lambda x:X.\lambda y:X.\,
b[X]\,y\,x,
$$
where $b[X]$ denotes type application.

Fix a closed $P$-term $R_\ast$, for example the representation
of $\lambda n:\Nat.\,\mathsf{t}$. Fix an effective coding of
term syntax. Let $R_n$ be the term coded by $n$ if that code
denotes a closed term of type $P$, and let $R_n=R_\ast$
otherwise. Type checking makes $n\mapsto R_n$ computable,
and every closed $P$-term occurs.

For the pairwise $\beta$-inequivalent Church numerals
$\underline n:=\Lambda X:\star.\lambda f:X\to X.\lambda x:X.\,f^n x$,
define
$$
s(M):=
\begin{cases}
R_n & \text{if } M\equiv_\beta\underline n,\\
R_\ast & \text{otherwise}.
\end{cases}
$$
The test is effective. Normalize $M$ using the two $\beta$-rules
specified above and check whether its normal form is
$\alpha$-equivalent to a Church numeral $\underline n$.
Normalization and confluence make this equivalent to testing
$M\equiv_\beta\underline n$. Thus $s$ is computable on closed
term syntax. Its definition gives
$M\equiv_\beta N\implies s(M)=s(N)$ and $s(\underline n)=R_n$.

\subsection{SE and DPC Hold, but DC Fails}

\subsubsection{SE: every definable function has a representing numeral.}

For closed $F:\Nat\to\B$, there exists $n$ with
$R_n=\overline F$. For closed $M:\Nat$,
$$
\ev_s(\underline n,M)
=E(s(\underline n),M)
=E(\overline F,M)
\equiv_\beta F\,M.
$$

\subsubsection{DPC: every closed diagonal instance is definable.}

Let $\delta_s:=\ev_s\circ\Delta_\Nat$. For every closed
$q:\Nat$, the expression $E(s(q),q)$ is a closed term of type
$\B$. Hence
$$
\delta_s\circ p_q=p_{E(s(q),q)}\in\Def_\BPLC(\1,\B).
$$
Every definable point of $\Nat$ has the form $p_q$, so
$\DPC_\BPLC^{\ev_s}(\Nat,\B)$ holds.

\subsubsection{DC: diagonal closure leads to contradiction.}

\paragraph{Boolean canonical forms.}
The shallow interpreter of Section~5.1 is a term of $F_\omega$,
and quotation is a metatheoretic construction. For a closed
$b:\mathbb{B}$, normalize $b$ and invert its typing derivation.
Its normal form begins with a type abstraction and two term
abstractions. The body is a normal term of the rigid type $X$
in the context $x:X,y:X$, up to conversion in the binder types.
Its head must be $x$ or $y$, and neither admits an elimination.
Thus the type erasure of $b$ reduces to one of the two projections.
Type erasure preserves $\beta$-conversion, and Boolean negation
interchanges the two erased projections. Confluence of untyped
$\beta$-reduction therefore gives
$b\not\equiv_\beta\mathsf{not}\,b$.

\paragraph{Failure of diagonal closure.}
The obstruction applies to every ambient transport
$s:\mathrm{Nat}\to P$ for which $\mathrm{ev}_s$ satisfies SE.
If $h(a)=\mathsf{not}(\mathrm{ev}_s(a,a))$ were definable, SE
would supply a definable index $q$ for $h$. Evaluating the
representation equation at $q$ would give
$$
\mathrm{ev}_s(q,q)\equiv_\beta
\mathsf{not}(\mathrm{ev}_s(q,q)),
$$
contradicting the preceding argument. Thus DC fails. Moreover,
a definition of $\delta_s(a)=\mathrm{ev}_s(a,a)$ would give a
definition of $h$ by composition with negation. A term defining
$s$ would in turn define $\delta_s$ by composing it with the
internal interpreter and applying the result to the input.
Hence both $\delta_s$ and $s$ are nondefinable.

So this presentation satisfies
$$
\SE_\BPLC^{\ev_s}(\Nat,\B)
\land
\DPC_\BPLC^{\ev_s}(\Nat,\B)
\land
\neg\DC_\BPLC^{\ev_s}(\Nat,\B).
$$

\subsection{Scope of the Construction}

The transport $s$ is computable on closed term syntax, and the
interpreter is definable in $F_\omega$. Their factorization
yields a homogeneous evaluator that satisfies SE. Each closed
diagonal instance is a closed Boolean term, which gives DPC.
The negation argument excludes a single $F_\omega$ term for
the uniform diagonal, and therefore also excludes a term for
the transport $s$. The obstruction applies to every transport
for this interpreter that gives SE.

\section{Conclusion}

A diagonal argument can produce an ambient fixed point outside
the selected definable points. For the universal partial Boolean
evaluator, strict negation forces this fixed point to be divergence,
and we characterize exactly which postcompositions preserve
definability of the diagonal. In $F_\omega$, every closed diagonal
instance of the transported evaluator is definable. The uniform
diagonal has no defining term. These examples exhibit failures of
diagonal-point closure and diagonal closure, respectively.

\section{AI Disclosure}

We used large language models to help organize and polish the
paper, refine definitions and proof arguments. The author takes responsibility for the
paper.

\bibliographystyle{ACM-Reference-Format}
\bibliography{sigconf}

\appendix

\section{The Untyped Lambda-Calculus Instance}
\label{app:ulc}

\subsection{The Application Evaluator}
\label{subsec:app-ev}

In ULC, operator, argument, and program representation all inhabit the
same universe $\Lambda$ of closed terms. Application therefore defines
an ambient evaluator $\ev:\Lambda\times\Lambda\to\Lambda$
by $\ev(M,N):=MN.$

Since $\beta$-equivalence is a congruence for application, the
evaluator is compatible with the equivalences chosen for the ULC
definability structure.

This homogeneous typing of operator and argument permits direct
self-application: $M\longmapsto MM.$

\subsection{SE in ULC}
\label{subsec:SE_ULC}

\begin{lemma}[SE of ULC]\label{lem:SE_ULC}
    $\SE_{\ULC}^\ev(\Lambda,\Lambda).$
\end{lemma}

\begin{proof}
Let $f\in\Def_\ULC(\Lambda,\Lambda)$ and choose $F\in\Lambda$
with $f(M)\equiv_\beta FM$ for all $M\in\Lambda$. For every
definable point $p_M$,
$$
\ev\circ\cp{p_F,p_M}
=p_{FM}
\equiv_\ULC^{(\1,\Lambda)}
f\circ p_M.
$$
Thus $p_F$ represents $f$, proving $\SE_\ULC^\ev(\Lambda,\Lambda)$.
\end{proof}

\subsection{DC in ULC}
\label{subsec:DC_ULC}

\begin{lemma}[DC of ULC]
\label{lem:DC_ULC} $\DC_{\ULC}^\ev(\Lambda,\Lambda).$
\end{lemma}

\begin{proof}[Proof with Curry Diagonal Transformer.]
Let $g\in\Def_{\ULC}(\Lambda,\Lambda).$
Choose a closed term $F\in\Lambda$ representing $g$, so that
$\forall_{M\in\Lambda}:g(M)\equiv_\beta FM.$

Define the Curry diagonal transformer
$D_F:=\lambda x.F(xx).$
For every $M\in\Lambda$,
$D_FM \to_\beta F(MM).$
Hence, $f_{D_F}(M) \equiv_\beta F(MM).$

On the other hand, the diagonal transform of $g$ is $d_g(M)=g(MM).$
Since $F$ represents $g$,
$g(MM) \equiv_\beta F(MM).$
Therefore,
$d_g\equiv_{\ULC}^{(\Lambda,\Lambda)}f_{D_F}.$

The map $f_{D_F}$ is definable, and the definability structure is
saturated under
$\equiv_{\ULC}^{(\Lambda,\Lambda)}.$
Hence,
$d_g\in\Def_{\ULC}(\Lambda,\Lambda).$
Therefore, $\DC_{\ULC}^\ev(\Lambda,\Lambda).$
\end{proof}

\subsection{DPC in ULC}\label{subsec:DPC_ULC}

\begin{lemma}[DPC of ULC]\label{lem:DPC_ULC}
    ULC is closed under definable points on terms, i.e. $\DPC_{\ULC}^\ev(\Lambda,\Lambda).$
\end{lemma}
\begin{proof}
For every $p_M\in\Def_\ULC(\1,\Lambda)$,
$\ev\circ\Delta_\Lambda\circ p_M=p_{MM}$.
Since $MM$ is closed, $p_{MM}\in\Def_\ULC(\1,\Lambda)$.
\end{proof}

\subsection{Curry's fixed point}\label{subsec:curry-dfpt}

By Lemmas~\ref{lem:SE_ULC},
\ref{lem:DPC_ULC}, and
\ref{lem:DC_ULC},
we will now have
$\SE_{\ULC}^\ev(\Lambda,\Lambda),$
$\DPC_{\ULC}^\ev(\Lambda,\Lambda),$
and
$\DC_{\ULC}^\ev(\Lambda,\Lambda).$
Hence, Theorem~\ref{thm:DFPT} yields
$$
\FPC_{\ULC}(\Lambda).
$$

The abstract construction can also be read directly in Curry's
fixed-point proof. Given a closed term $F$, define $D_F:=\lambda x.F(xx).$
The term $D_F$ represents the modified diagonal transform associated
with $F$. The final diagonal self-instantiation is $D_FD_F,$
and
$$
D_FD_F
=
(\lambda x.F(xx))D_F
\to_\beta
F(D_FD_F).
$$

Thus, Curry's construction realizes the three ingredients of DFPT
concretely: SE provides representation by lambda terms; 
DPC permits the relevant representative to be self-applied as a definable point;
and DC provides the diagonal transformer $D_F$.

\subsection{Direct and Coded Diagonalization}\label{subsec:direct-coded}

ULC realizes diagonal self-reference directly through self-application:
$M \mapsto MM.$

In representation-mediated fixed-point constructions, the corresponding
operation acts on a representation of syntax, schematically:
$$
c
\mapsto
\operatorname{Sub}(c,c).
$$

Likewise, Curry's self-instantiation
$$
D_FD_F
$$
plays the same structural role as a coded construction in which a
representation of a diagonal transformer is supplied to itself.


\end{document}